\pdfoutput=1
\documentclass[letterpaper,twocolumn,10pt]{article}
\usepackage{tex/usenix2019_v3}

\usepackage{booktabs}
\usepackage{subcaption}
\usepackage{xspace}
\usepackage{listings}
\usepackage{multirow}
\usepackage{array}
\usepackage{ragged2e}
\usepackage{graphicx}
\usepackage{enumitem}
\usepackage{amsmath}

\usepackage{amssymb}
\usepackage{algorithm}
\usepackage{algpseudocode}
\usepackage{pifont}
\usepackage{tabularx}
\usepackage{float}
\makeatletter
\renewcommand\fs@ruled{\def\@fs@cfont{\bfseries}\let\@fs@capt\floatc@ruled
  \def\@fs@pre{\hrule height.8pt depth0pt \kern2pt}%
  \def\@fs@post{\kern2pt\hrule\kern-12pt\relax}%
  \def\@fs@mid{\kern2pt\hrule\kern2pt}%
  \let\@fs@iftopcapt\iftrue}
\makeatother
\usepackage{placeins}
\usepackage[capitalise]{cleveref}
\expandafter\def\expandafter\UrlBreaks\expandafter{\UrlBreaks\do\-\do\_}
\usepackage[normalem]{ulem}

\newcommand{\parh}[1]{\noindent\textbf{#1}}

\newcommand{\cicc}{\texttt{cicc}\xspace}
\newcommand{\ptxas}{\texttt{ptxas}\xspace}

\newcommand{\nvcc}{\texttt{nvcc}\xspace}

\newtheorem{definition}{Definition}[section]

\definecolor{codebg}{RGB}{248,248,248}
\definecolor{numcol}{RGB}{145,145,145}
\definecolor{keycol}{RGB}{0,63,155}
\definecolor{typecol}{RGB}{0,115,95}
\definecolor{fncol}{RGB}{140,40,120}
\definecolor{strcol}{RGB}{145,75,20}
\definecolor{cmtcol}{RGB}{0,100,0}

\definecolor{preconditionbody}{RGB}{80,100,80}
\definecolor{preconditiontag}{RGB}{180,70,60}
\definecolor{preconditionbg}{RGB}{248,248,248}
\lstdefinelanguage{preconditiondialogue}{
  sensitive=true,
  morecomment=[s]{**}{**},
}
\lstdefinestyle{preconditiondialogue}{
  language=preconditiondialogue,
  basicstyle=\ttfamily\footnotesize\color{preconditionbody},
  commentstyle=\ttfamily\bfseries\color{preconditionbody},
  moredelim=[s][\ttfamily\color{preconditiontag}]{<}{>},
  backgroundcolor=\color{preconditionbg},
  frame=none,
  numbers=none,
  breaklines=true,
  breakatwhitespace=false,
  columns=fullflexible,
  keepspaces=true,
  showstringspaces=false,
  escapeinside={(*@}{@*)},
  aboveskip=4pt,
  belowskip=2pt,
}

\lstdefinestyle{clike}{
  language=[ISO]C++,
  keywordstyle=\color{keycol}\bfseries,
  keywordstyle=[2]\color{typecol},
  keywordstyle=[3]\color{fncol},
  keywordstyle=[4]\color{strcol},
  commentstyle=\color{cmtcol},
  stringstyle=\color{strcol},
  showstringspaces=false,
  deletekeywords={bool,char,double,float,int,long,short,signed,unsigned,void,wchar_t,__half,__half2,uint32_t,true,false,nullptr,NULL},
  morekeywords={__global__,__device__,__host__,__shared__,__constant__,__managed__,__restrict__,__forceinline__,__noinline__,__launch_bounds__,__align__},
  morekeywords=[2]{bool,char,double,float,int,long,short,signed,unsigned,void,wchar_t,size_t,int8_t,int16_t,int32_t,int64_t,uint8_t,uint16_t,uint32_t,uint64_t,__half,__half2,float2,float3,float4,int2,int3,int4,uint2,uint3,uint4},
  morekeywords=[3]{threadIdx,blockIdx,blockDim,gridDim,warpSize,__syncthreads,__threadfence,__threadfence_block,__float_as_uint,make_float4,fmaf},
  morekeywords=[4]{true,false,nullptr,NULL},
}

\lstdefinestyle{base}{
  language=C,
  basicstyle=\ttfamily\fontsize{8.0}{8.6}\selectfont,
  keywordstyle=\color{keycol}\bfseries,
  commentstyle=\color{cmtcol}\itshape,
  backgroundcolor=\color{codebg},
  frame=tb,
  framesep=4pt,
  framerule=0.4pt,
  rulecolor=\color{black!22},
  numbers=left,
  numberstyle=\ttfamily\fontsize{5.5}{8.6}\selectfont\color{numcol},
  numbersep=6pt,
  xleftmargin=17pt,
  xrightmargin=4pt,
  breaklines=false,
  showstringspaces=false,
  tabsize=2,
  morekeywords={__global__,__shared__,__half,__half2,uint32_t},
  aboveskip=0pt,
  belowskip=0pt,
  escapeinside={/*@}{@*/},
}
\lstdefinestyle{cuda}{style=base,style=clike}

\lstdefinestyle{pythonhighlight}{
  language=Python,
  keywordstyle=\color{keycol}\bfseries,
  keywordstyle=[2]\color{typecol}\bfseries,
  keywordstyle=[3]\color{fncol},
  commentstyle=\color{cmtcol}\itshape,
  stringstyle=\color{strcol},
  morekeywords=[2]{None,True,False},
  morekeywords=[3]{torch},
  showstringspaces=false,
}
\lstdefinestyle{python}{style=base,style=pythonhighlight}

\lstdefinelanguage{typedir}{
  sensitive=true,
  alsoletter={_},
  morecomment=[l]{//},
  morestring=[b]",
  morekeywords={AllocShared,StoreElement,LoadElement,BeginIf,EndIf,Fence,Barrier,BeginFor,EndFor,UnrollHint,Reassign},
  morekeywords=[2]{u32,f32,f32x4},
  morekeywords=[3]{BinaryOperation,Compare,Convert,Select,Fma,MixBits},
  morekeywords=[4]{block,true,false},
}
\lstdefinestyle{typedir}{
  style=base,
  language=typedir,
  keywordstyle=\color{keycol}\bfseries,
  keywordstyle=[2]\color{typecol}\bfseries,
  keywordstyle=[3]\color{fncol},
  keywordstyle=[4]\color{strcol},
  stringstyle=\color{strcol},
  commentstyle=\color{cmtcol}\itshape,
}

\definecolor{tplkw}{RGB}{0,63,155}     %
\definecolor{tpltype}{RGB}{0,115,95}   %
\definecolor{tplfn}{RGB}{140,40,120}   %
\definecolor{hla}{RGB}{252,228,220}    %
\definecolor{hlb}{RGB}{226,243,227}    %
\definecolor{hlc}{RGB}{255,246,214}    %
\definecolor{hld}{RGB}{221,240,246}    %
\definecolor{hle}{RGB}{238,231,247}    %
\definecolor{hlf}{RGB}{255,233,210}    %
\newcommand{\tkw}[1]{\textcolor{tplkw}{\bfseries #1}}
\newcommand{\tty}[1]{\textcolor{tpltype}{\bfseries #1}}
\newcommand{\tfn}[1]{\textcolor{tplfn}{#1}}
\newcommand{\hlbox}[2]{\begingroup\setlength{\fboxsep}{1pt}\colorbox{#1}{\strut #2}\endgroup}

\lstdefinestyle{tpl}{
  style=base,
  language={},
  basicstyle=\ttfamily\fontsize{8.0}{9.4}\selectfont,
  alsoletter={_0123456789},
  morekeywords={template,shared,for,in,pragma,unroll},
  keywordstyle=\color{tplkw}\bfseries,
  morekeywords=[2]{u32,f4},
  keywordstyle=[2]\color{tpltype}\bfseries,
  morekeywords=[3]{defs,defs4,write,write4,publish,publish4,read,read4,fence_block,barrier,fma,mix,global_thread_id,threadIdx},
  keywordstyle=[3]\color{tplfn},
}

\lstdefinestyle{artifactcode}{
  basicstyle=\ttfamily\scriptsize,
  columns=fullflexible,
  keepspaces=true,
  breaklines=true,
  showstringspaces=false,
  numbers=left,
  numbersep=4pt,
  xleftmargin=12pt,
  xrightmargin=4pt,
  framexleftmargin=8pt,
  belowskip=2pt,
}
\lstdefinestyle{artifactc}{style=artifactcode,style=clike}
\lstdefinestyle{artifactpython}{style=artifactcode,style=pythonhighlight}

\hypersetup{pdfauthor={Xingzhi Zhang, Wai Kin Wong, Dongwei Xiao, Yiteng Peng, Kunpeng Zhang, Shuai Wang},pdftitle={Optimization-Targeted Fuzzing of Closed-Source CUDA Compilers with Parameterized Templates}}
\title{Optimization-Targeted Fuzzing of Closed-Source CUDA Compilers \\
  with Parameterized Templates}
\author{%
{\rm Xingzhi Zhang}$^{1}$ \quad
{\rm Wai Kin Wong}$^{1}$ \quad
{\rm Dongwei Xiao}$^{2}$\\
{\rm Yiteng Peng}$^{1}$ \quad
{\rm Kunpeng Zhang}$^{1}$ \quad
{\rm Shuai Wang}$^{1}$\\[0.45em]
$^{1}$The Hong Kong University of Science and Technology \qquad
$^{2}$University of Birmingham\\[0.3em]
{\small\rm\texttt{\{xzhanglb, wkwongal, ypengbp, shuaiw\}@cse.ust.hk}, \texttt{kzhangcl@connect.ust.hk}, \texttt{d.xiao.2@bham.ac.uk}}%
}

\begin{document}
\maketitle

\begin{abstract}

NVIDIA's CUDA compiler is foundational system software in modern GPU-accelerated 
infrastructure. To achieve high performance, the CUDA compiler applies aggressive 
optimizations when lowering parallel kernels into GPU machine code.
However, faulty optimizations can silently corrupt kernel results without crashing, 
threatening the reliability of downstream GPU workloads.
Existing GPU compiler fuzzers prioritize general program diversity and rarely 
preserve the structural conditions required to trigger deep optimizations.
Meanwhile, the closed-source nature of the CUDA compiler limits existing 
optimization-guided fuzzers that require compiler source code.

We present a framework for systematically testing the correctness of 
optimizations in closed-source CUDA compilers. Our framework uses semantic-guided binary 
analysis to recover optimization conditions and automatically constructs parameterized 
program templates. Each template locks triggering structures into a fixed skeleton 
while exposing value and fragment holes. A local typed-IR generator then 
instantiates these holes to rapidly explore optimization decision spaces. Over a 
two-month campaign, our framework uncovered 69 distinct bugs in production CUDA compilers,
all confirmed or fixed by NVIDIA. The oldest bug dates back to CUDA 7 and has 
persisted for over 11 years.

\end{abstract}

\setlength{\emergencystretch}{1.5em}
\section{Introduction}
\label{sec:intro}

GPU-accelerated systems have become essential computing infrastructure, powering 
critical workloads across deep learning~\cite{10.1145/3600006.3613165, 318387}, 
databases~\cite{318547, 10.1145/2517349.2522715}, and scientific 
computing~\cite{3026877.3026899, 318632}. All these systems rely on NVIDIA's CUDA compiler, 
whether built with PyTorch~\cite{3454287.3455008}, JAX~\cite{jax2018github}, and 
Triton~\cite{10.1145/3315508.3329973} or custom handwritten kernels.
Because high-level tensor operations and parallel kernels ultimately lower through 
this toolchain into GPU machine code, CUDA compiler correctness is foundational to 
GPU system reliability.

To enhance hardware performance, GPU compilers apply aggressive optimizations when 
lowering parallel kernels into machine binaries~\cite{308722,318581,3291168.3291211,10.1145/3575693.3576933,298770}.
However, a faulty optimization can silently alter program semantics while still 
producing a valid executable binary~\cite{258854,10.1145/3600006.3613140,10.1145/3575693.3575707,3620237.3620442,tan2026provingwrongprogrammiscompilations}.
Such silent miscompilations can corrupt downstream workloads without raising
runtime errors, making compiler validation a
core systems-reliability problem~\cite{258854,258848,10.1145/3600006.3613140,10.1145/3830418.3843907}.
Systematically validating CUDA compiler optimizations therefore provides a critical 
perspective on GPU system reliability, exposing toolchain defects before they 
silently compromise framework- and application-level computations.

\begin{figure}[tbp]
\begin{lstlisting}[style=python, columns=fullflexible, keepspaces=true, breaklines=true,
  caption={An attention kernel affected by a CUDA compiler bug that silently assigns zero attention scores to all keys when the prefix length reaches 32K.},
  label={lst:softmax}, aboveskip=6pt, belowskip=-8pt,escapeinside={(*@}{@*)}]
def attention(q, k, v, prefix):
    origin = (-prefix.to(torch.int32))
              .to(torch.int16).to(torch.int32)
    keys = torch.arange(k.shape[-2], device=q.device)
    mask = keys[None, :] + origin[:, None] < 0
    return F.scaled_dot_product_attention(
                  q, k, v, attn_mask=mask)
\end{lstlisting}
\end{figure}%

\underline{\textit{Example}}: 
\cref{lst:softmax} shows how a real CUDA compiler bug we uncovered can adversely 
affect an attention kernel. The kernel executes 
without error but produces incorrect outputs. During compilation, the CUDA 
compiler's instruction-fusion optimization mishandles the narrow-integer computation 
when \texttt{prefix} reaches the 16-bit boundary of 32,768. As a result, the 
compiled kernel assigns zero attention scores to all query keys, and the output is a zero tensor.  Such 
miscompilations introduce silent data corruption without raising any runtime 
failure, compromising the correctness of LLM serving systems that depend on CUDA technology.

Testing CUDA compilers remains challenging. \cicc, the high-level optimizer, and \ptxas, the backend code generator, are closed-source binaries, making white-box testing approaches infeasible. While black-box fuzzers like CUDAsmith~\cite{cudasmith2020} can generate CUDA programs without accessing compiler internals, they are limited in generating CUDA programs that satisfy the structural conditions required to trigger deep optimizations. Systematically validating closed-source CUDA compiler optimizations faces three
key challenges:

\begin{figure}[tbp]
\begin{lstlisting}[style=cuda, columns=fullflexible, keepspaces=true, breaklines=true,
  caption={Source-level conditions for testing values live across block synchronization.},
  label={lst:sync-example}, aboveskip=6pt, belowskip=-8pt,escapeinside={(*@}{@*)}]
  __shared__ unsigned smem[128];
  unsigned t = threadIdx.x;

  unsigned v0 = in[2 * t];          
  unsigned v1 = in[2 * t + 1] ^ v0; 
  smem[t] = v0 + v1;
  __syncthreads();                  
  unsigned p = smem[(t + 1) % 128]; 
  out[t] = (v0 ^ p) + v1;           
\end{lstlisting}
\end{figure}%

\parh{Challenge 1: Discovering Optimization Conditions Without Compiler Source Code.}
To systematically test CUDA compiler optimizations, we first need to know which
optimizations exist and what conditions trigger them.
However, discovering these conditions is difficult, especially in a closed-source
compiler like CUDA. Without access to compiler source code, we cannot inspect internal optimization implementations to derive their triggering conditions directly. Moreover, high-level CUDA programs go through a deep compilation pipeline, making it
hard to discover which CUDA program structures can trigger optimizations that are deep in the pipeline.

\parh{Challenge 2: Expressing Optimization Conditions.}
Even after optimization conditions are discovered, systematically expressing these conditions is non-trivial. Triggering optimizations often requires intricate control- and data-flow dependencies in high-level CUDA code. For example, testing optimizations on values live across synchronization (\cref{lst:sync-example}) requires intricate sets of constraints. \texttt{v0} and \texttt{v1} must be defined
before \texttt{\_\_syncthreads()} and used in \texttt{out[t]} afterward, while
the program must ensure shared-memory accesses stay race-free. Expressing these interdependent constraints without breaking either the optimization condition or GPU validity is difficult and error-prone.

\parh{Challenge 3: Diversifying Test Programs While Preserving Optimization Conditions.}
Besides expressing the optimization conditions in CUDA structures, we need to translate these expressions into diverse test cases to explore the optimization decision space. Misoptimizations often surface only at specific boundaries, such as
when live variables spill registers or loop trip counts cross cost thresholds.
Exploring these cases requires varying surrounding data and control flow
patterns without breaking the encoded conditions. However, random mutation easily destroys these structural conditions, while
using an LLM to generate every variant is too slow and costly.

To overcome these challenges, we present an optimization-targeted testing
framework for CUDA compilers. Our framework addresses them with three solutions:

\parh{Solution 1: Binary-Grounded Optimization Condition Recovery and Validation.}
For Challenge 1, our framework discovers candidate optimization conditions from compiler
binaries. The recovery relies on three types of semantic information in compiler
binaries: pass names, diagnostic strings, and configuration knobs. This
information identifies optimization implementations
and their decision points. It also links each condition to the binary
evidence used to recover it. Our framework validates candidates through paired
compilation tests using compiler diagnostics and emitted SASS as feedback.

\begin{figure*}[t]
    \centering
    \includegraphics[width=\textwidth]{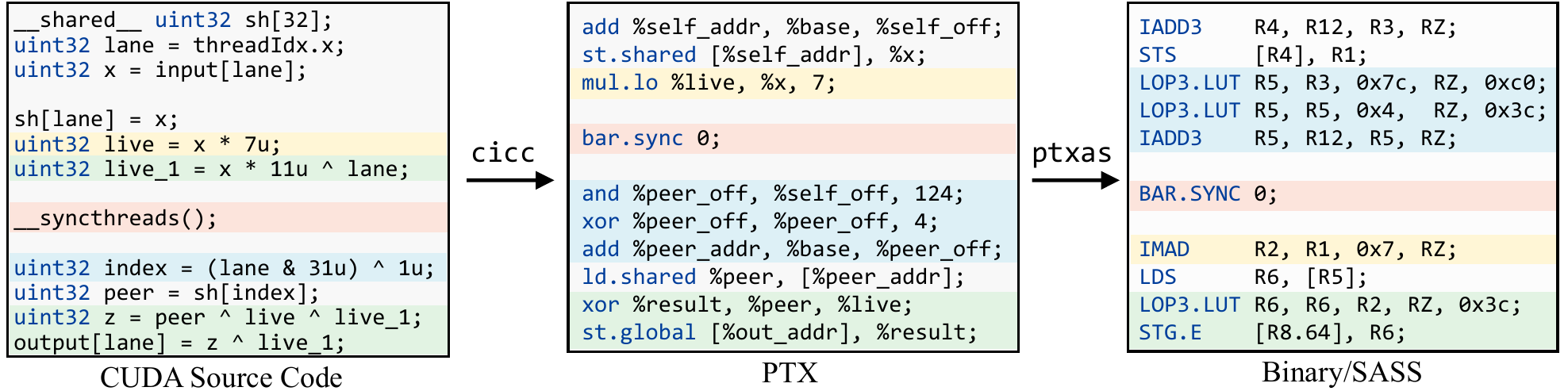}
    \vspace{-8pt}
    \caption{Structural combination of
    shared-memory communication, synchronization, and cross-barrier live values
    jointly triggers optimizations of \hlbox{hlc}{instruction rescheduling},
    \hlbox{hlb}{dead code elimination}, and \hlbox{hld}{address computation hoisting}.}
    \label{fig:bg-optcase}
    \vspace{-12pt}
\end{figure*}

\parh{Solution 2: Encoding Optimization Conditions Into Program Templates.}
For Challenge 2, our framework constructs templates to
encode optimization conditions. An LLM selects and composes compatible conditions 
across multiple passes and translates them into program templates.
Each template captures operations, control flow, and data 
dependencies in a \emph{skeleton}, preserving the structure
needed to exercise target optimizations while allowing diverse instantiations.

\parh{Solution 3: Parameterized Exploration via Typed-IR Instantiation.}
For Challenge 3, our framework parameterizes each template with \emph{value holes}
and \emph{fragment holes}, and instantiates them through
a context-sensitive typed-IR generator. Value holes expose decision parameters
such as live-variable counts and loop trip counts, while fragment holes vary
expressions and local control flow around the skeleton. Without per-test
LLM calls, the generator explores diverse optimization spaces while
tracking variable scopes, control-flow uniformity, and memory bounds for SIMT safety.

We evaluate our framework on production NVIDIA CUDA compilers 
against CUDAsmith~\cite{cudasmith2020}. With a one-time offline cost 
of \$2, our framework achieves 3.8$\times$ higher generation throughput than CUDAsmith 
while uncovering 5.6$\times$ as many distinct bugs (28 vs.\ 5) over 20,000 tests 
and 8.6$\times$ as many (26 vs.\ 3) over 24 hours. During a two-month testing 
campaign, our framework uncovered 69 distinct bugs in CUDA compilers, 
including 67 silent misoptimizations. 
The oldest misoptimization persisted for over 11 years since CUDA 7.
NVIDIA confirmed or fixed all 69 bugs. We make three contributions:
\vspace{-2pt}
\begin{itemize}[leftmargin=*,topsep=4pt,partopsep=0pt]
  \item 
  Conceptually, we first propose an optimization-targeted approach to systematically 
  testing closed-source CUDA compilers. We observe that simply adding GPU-specific 
  primitives to a generator is unable to effectively trigger compiler optimizations. 
  Effectively testing optimizations requires recovering optimization-triggering 
  conditions and preserving them during test generation.
  \vspace{-5pt}
  \item 
  Technically, we develop a framework that leverages semantic information to guide LLM-based 
  binary analysis and recover optimization conditions. It translates these conditions 
  into parameterized program templates and employs a typed IR-based generator to 
  produce diverse test cases while preserving optimization-relevant constraints.
  \vspace{-5pt}
  \item Empirically, we evaluate our framework on CUDA compilers across 3 GPU architectures. During a two-month campaign, our framework uncovers 69 distinct compiler bugs, including 67 incorrect optimizations. All are
  confirmed or fixed. Under the same test-generation budget, our framework exposes 
  more distinct compiler bugs than CUDAsmith.
\end{itemize}

\section{Background and Motivation}
\label{sec:background}
\subsection{CUDA Execution Model and Compiler}

CUDA uses the Single-Instruction, Multiple-Thread (SIMT) model to execute 
parallel threads grouped into warps and blocks~\cite{nvidia-cuda-programming-guide}. Threads 
access distinct memory spaces (global, shared, local, and registers) and 
coordinate within blocks via barriers (e.g., \_\_syncthreads()) and memory 
fences. Compiling CUDA kernels safely requires preserving both sequential 
data dependencies and SIMT invariants, including warp-uniform barrier 
and race-free shared-memory ordering \cite{nvidia-best-practices}.

In CUDA's compilation pipeline, the \texttt{nvcc}
driver~\cite{nvidia-nvcc} invokes two closed-source device compilers: \texttt{cicc}
and \texttt{ptxas}. Specifically, \texttt{cicc} lowers CUDA C++ to PTX, and
\texttt{ptxas} translates PTX into native GPU machine code (SASS)~\cite{nvidia-binary-utils}.
ML frameworks such as PyTorch~\cite{3454287.3455008}, JAX~\cite{jax2018github},
and Triton~\cite{10.1145/3315508.3329973} also rely on these toolchains for code generation. To improve
kernel performance, \texttt{cicc} and \texttt{ptxas} apply dozens of optimization
passes, including loop unrolling, predication, cross-barrier scheduling, and
register allocation, where any faulty pass can silently corrupt results.

\begin{figure*}[htbp]
    \centering
    \includegraphics[width=\textwidth]{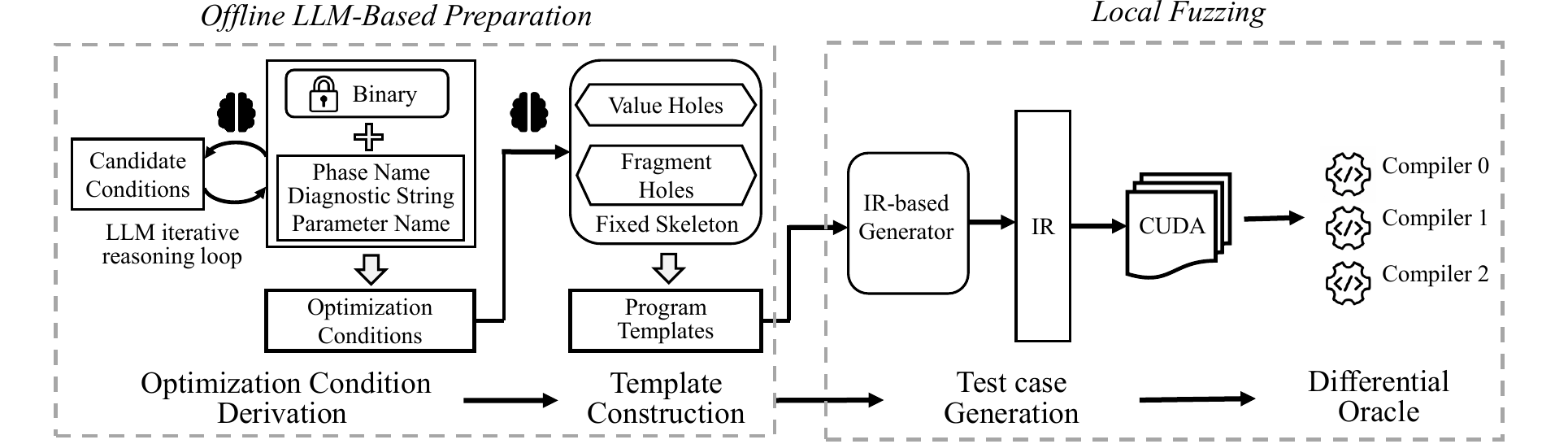}
    \caption{Three-stage workflow. Binary analysis and targeted compilation
    tests identify optimization conditions; the LLM constructs parameterized 
    program templates; and the
    generator instantiates templates in typed IR and lowers them to executable
    CUDA test cases.}
    \label{fig:overview}
\end{figure*}

\subsection{Limitations of Existing GPU Compiler Fuzzing Methods}

\parh{Unconstrained GPU-Aware Generation.}
Random generators like CUDAsmith~\cite{cudasmith2020} generate test cases 
by combining GPU-specific primitives. However, the presence of these primitives does not by itself
establish the structural relationships needed to trigger specific compiler
optimizations. Many optimizations depend on data dependencies,
control flow, and memory access patterns. Randomly generated or mutated programs can
preserve syntactic diversity, but fail to generate patterns required to trigger 
deep optimizations.

\parh{Source-Dependent and Online LLM Fuzzing.} 
Optimization-guided fuzzers such as WhiteFox \cite{whitefox}, Optimuzz \cite{optimuzz}, 
and TargetFuzz \cite{targetfuzz2025} extract optimization conditions from compiler source code, 
unit-test corpora, or pass-specific instrumentation.
However, none of these resources are available for closed-source CUDA binaries.
In addition, these methods rely on 
online LLM generation or feedback-guided mutation that bottlenecks throughput.

\subsection{Motivating Example}
\label{sec:motivation-example}

\cref{fig:bg-optcase} illustrates how a structured CUDA program can expose different 
optimizations. The example defines values before a block-wide barrier and
uses them in computations after synchronization. It also includes shared-memory 
communication between threads. Comparing the CUDA source, PTX, and SASS reveals 
three optimization behaviors.

\parh{Instruction Rescheduling.} The multiplication \texttt{live = x * 7u} appears before the 
barrier in both CUDA source and PTX. However, its corresponding SASS instruction, 
\texttt{IMAD}, is scheduled after \texttt{BAR.SYNC}. This transformation changes 
which physical registers remain live across synchronization.

\parh{Dead Code Elimination.} The value \texttt{live\_1} is 
defined before the 
barrier and used afterward. However, its contributions cancel out in the final 
expression. The compiler removes the multiplication and XOR
operations during PTX generation, leaving no related instructions in SASS.

\parh{Address Computation Hoisting.} The shared-memory address is calculated after 
the barrier in CUDA source and PTX. In SASS, the address calculation is moved 
before \texttt{BAR.SYNC}, while the load remains after the barrier.
This preserves synchronization while hoisting the address
computation.

\parh{Design Implications.}
This example motivates two core requirements for testing CUDA compiler
optimizations. First, we need to recover \emph{optimization conditions}
from closed-source binaries. Triggering optimizations depends on structural 
relationships (e.g., the non-canceling cross-barrier def-use
chain in \texttt{live} vs.\ \texttt{live\_1}) rather than isolated instructions.
Second, we need a representation that preserves these
relationships across generated tests without sacrificing input diversity.
These requirements motivate our framework to recover optimization conditions
from compilers and encode them into parameterized program templates. In each
template, a fixed skeleton retains optimization-triggering structures, while
value and fragment holes enable diverse test generation.

\section{Design}
\label{sec:design}

Our framework automatically generates and instantiates program templates
to fuzz CUDA compiler optimizations. \Cref{fig:overview} shows its
three stages. 
First, guided by semantic information in compiler binaries, an LLM traces
optimization decision logic and uses paired compilation tests to recover
optimization conditions
(\cref{sec:binary-recovery}).
Second, the LLM translates these optimization conditions into parameterized program
templates. Their fixed skeletons preserve optimization-triggering structures and
expose value and fragment holes for variation (\cref{sec:synthesis}).
Finally, a context-sensitive typed-IR generator fills these holes and lowers the
resulting IR into executable CUDA test cases (\cref{sec:test-generation}).

\lstdefinestyle{recovery}{
  style=clike,
  basicstyle=\ttfamily\scriptsize,
  columns=fullflexible,
  keepspaces=true,
  breaklines=true,
  showstringspaces=false,
  numbers=left,
  numbersep=4pt,
  xleftmargin=12pt,
  xrightmargin=4pt,
  framexleftmargin=8pt,
  aboveskip=2pt,
  belowskip=2pt
}

\subsection{Recovering and Validating Optimization Conditions from Compiler Binaries}
\label{sec:optimization-recovery}
\label{sec:binary-recovery}%
\begin{figure*}[htbp]
  \centering
  \includegraphics[width=\textwidth]{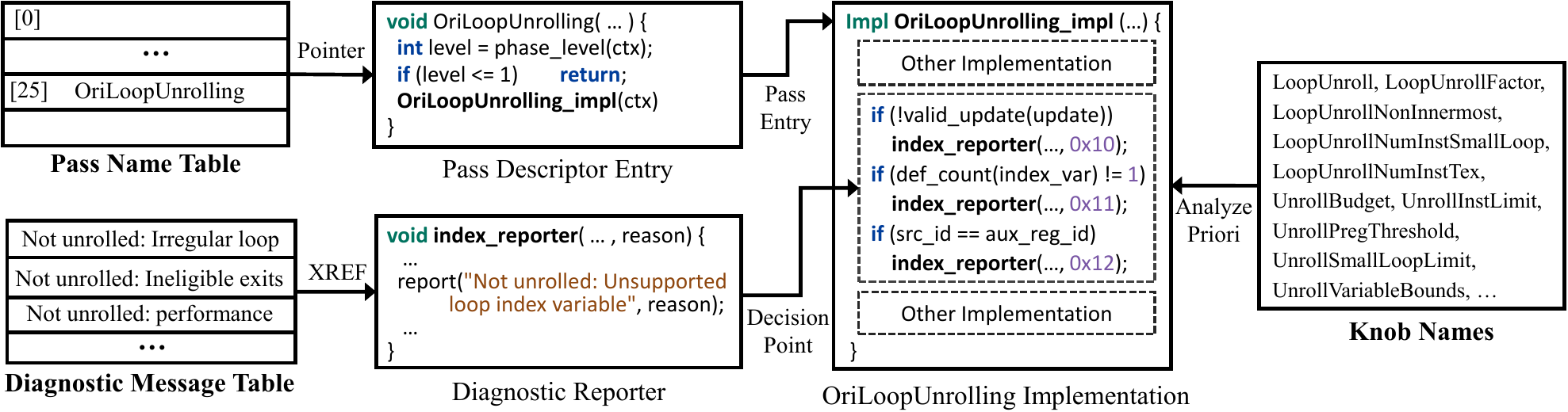}
  \caption{Binary-grounded analysis of the \texttt{OriLoopUnrolling} pass by correlating semantic information from the binary.}
  \label{fig:binary-recovery}
\end{figure*}

\parh{Challenges of Optimization Analysis.}~Testing CUDA compiler optimizations requires identifying the conditions that trigger them, but closed-source binaries pose two practical obstacles. First, \cicc and \ptxas are
large, with 89 MB and 47 MB in size, respectively, making full reverse engineering to uncover optimization conditions costly. Second, optimization code must be isolated from the rest of each binary. Our
call-graph analysis shows that optimization passes and their callees comprise
only 20\% of the binary; the remaining 80\% consists mainly of PTX parsing and
instruction-encoding handlers. Full-binary analysis therefore spends most of
its effort on frontend and encoding paths rather than optimization logic.

\parh{Observation: Semantic Information in Compiler Binaries.}~Despite these challenges,
compiler binaries contain semantic information that supports development,
profiling, and internal tuning. Pass names, diagnostic strings, and
configuration knobs provide clues about optimization logic. We use these
artifacts to locate optimization implementations and their decision points.

The recovery process consists of four steps, as shown in
\cref{fig:binary-recovery}. In the first step, our framework extracts semantic
information from the compiler binary. Then, the LLM uses pass
names to locate the pass implementation. Third, it uses diagnostic strings to
locate decision points and interprets their guards as candidate conditions.
Finally, it validates these
candidates with paired compilation tests. We illustrate the process using loop
unrolling in CUDA 13.3 \texttt{ptxas}.

\parh{Step 1: Extracting Semantic Information.}
The string tables contain three types of semantic information: (i)~pass names,
(ii)~diagnostic strings, and (iii)~configuration knobs. \emph{Pass names}
identify optimization passes, \emph{diagnostic strings} explain why a pass
rejects a given input, and \emph{configuration knobs} suggest parameters that
influence the pass.

For instance, the pass name table in \cref{fig:binary-recovery} contains a string, \texttt{OriLoopUnrolling}, which is the name of the loop-unrolling optimization pass. The diagnostic string table contains related rejection reasons, such as
\texttt{irregular loops} and
\texttt{unsupported loop exit conditions}. The knob name table contains
related knobs, such as \texttt{UnrollInstLimit} and
\texttt{LoopUnrollFactor}. These names suggest that code size and unrolling
factors may affect the optimization.

\parh{Step 2: Locating the Pass Implementation.}
The LLM then explores the binary iteratively to discover each optimization's
implementation. Starting from a pass name in the pass name table
(\cref{fig:binary-recovery}), it uses the name's index, which is 25 for
\texttt{OriLoopUnrolling}, to look up the corresponding entry in the pass
descriptor table. Inspecting this descriptor reveals that it only performs
preliminary checks, such as checking \texttt{phase\_level}, before delegating
to another function. The LLM recognizes this wrapper layer and follows the
call to reach the pass's core implementation, \texttt{OriLoopUnrolling\_impl}.

\parh{Step 3: Locating and Interpreting Decision Points.}
\Cref{fig:binary-recovery} shows how our framework locates decision points from a
diagnostic string.
Starting from \texttt{Not unrolled: Unsupported loop index variable}, we follow
its cross-reference to \texttt{index\_reporter} and then trace the reporter's
callers back to the pass implementation. Each call site is guarded by a
condition that determines whether loop unrolling is rejected.
For each decision point, the LLM examines the guard and its operands in the
decompiled code, then interprets them as a candidate condition on the input
program.
The knob names extracted in Step~1 help the LLM interpret guards that encode
thresholds or costs.
Eligibility conditions concern whether a loop can be unrolled, while
profitability conditions concern whether the compiler chooses to unroll it.

\underline{\textit{Example: An Eligibility Condition.}}
\Cref{lst:def-count} shows the guard for the single-definition check.
Line~\ref{line:def-count-lookup} retrieves the loop-index record, while
lines~\ref{line:def-count-check}--\ref{line:def-count-return} reject the loop
when its index does not have exactly one definition. Guided by the diagnostic
string and standard SSA loop idioms, the LLM therefore hypothesizes a
single-definition constraint for verification in Step~4.

\begin{lstlisting}[style=recovery, escapeinside={(*@}{@*)},
    caption={Part of the annotated decompiled code in the loop-unrolling pass.},
    label={lst:def-count}]
IndexInfo *index = reg_table[loop->index_reg]; (*@\label{line:def-count-lookup}@*)
if (index->definition_count != 1) { (*@\label{line:def-count-check}@*)
  index_reporter(loop, 0x11);
  return REJECT; (*@\label{line:def-count-return}@*)
}
\end{lstlisting}

\begin{lstlisting}[style=recovery, float=b, aboveskip=-4pt, belowskip=0pt, escapeinside={(*@}{@*)},
    caption={Profitability check in the loop-unrolling pass.},
    label={lst:unrolling-cost}]
int growth = (factor - 1) * (body_size - eliminated); (*@\label{line:profit-growth}@*)
int budget = 140 + 46 * saving_pct; (*@\label{line:profit-budget}@*)
if (growth <= budget && expanded_size <= full_size_limit) (*@\label{line:profit-full-check}@*)
  return FULL_UNROLL; (*@\label{line:profit-full-return}@*)
if (body_size < 4 && saving_pct == 0) { (*@\label{line:profit-reject-check}@*)
  index_reporter(loop, 7);
  return NO_UNROLL; (*@\label{line:profit-reject-return}@*)
}
return PARTIAL_UNROLL; (*@\label{line:profit-partial}@*)
\end{lstlisting}

\underline{\textit{Example: A Profitability Condition.}}
Following the diagnostic string \texttt{Not unrolled: performance} leads to the cost
evaluation in \cref{lst:unrolling-cost}. This code compares the estimated code
growth $G$ against the allowed budget $L$:
\begin{equation}
G=(T-1)(B-E), \qquad L=140+46P,
\end{equation}
where $T$ is the unroll count, $B$ is the loop-body size, $E$ is the number of
eliminated instructions, and $P$ is the estimated savings percentage.
Lines~\ref{line:profit-growth}--\ref{line:profit-budget} compute these two
values. If $G \leq L$ and the expanded loop satisfies the size limit,
lines~\ref{line:profit-full-check}--\ref{line:profit-full-return} select full
unrolling. If $B<4$ and $P=0$,
lines~\ref{line:profit-reject-check}--\ref{line:profit-reject-return} reject
the transformation; otherwise, line~\ref{line:profit-partial} selects partial
unrolling.

\parh{Step 4: Validating Candidate Conditions.}
Because raw decompiled code lacks source-level types and field names, static
hypotheses from Step~3 can be ambiguous and require empirical verification.
We therefore use an iterative reasoning loop~\cite{NEURIPS2023_91edff07} to
validate candidate conditions with paired compilation tests. At each iteration, the
LLM receives the current interpretation, the candidate condition, and a fact
record containing pass names, call relations, decompiled code, and evidence
links. To test the candidate, it synthesizes two programs that differ only in the
target operation or parameter, leaving the surrounding loop structure fixed.
\Cref{lst:candidate-condition} illustrates this query and the resulting 
candidate for reason \texttt{0x11}.

\begin{lstlisting}[style=preconditiondialogue, breakatwhitespace=true,
    caption={Illustrative query and candidate condition for the single-definition check.},
    label={lst:candidate-condition}]
(*@\ding{172}@*) <Candidate query>
In OriLoopUnrolling, *(int *)(lVar11 + 0x18) != 1 leads to 
the unsupported-index diagnostic with reason 0x11, and 
offset 0x18 is compared against small bounds elsewhere. 
Analyze this guard to infer a candidate condition. Propose 
two tests that differ only in how the index variable is 
updated.

<Candidate output>
To pass the recovered check, the index variable must have 
a single definition, such as i += 1. Compare a single 
update against a two-branch if-else update in otherwise 
identical loops.
\end{lstlisting}

\emph{Compilation Feedback.} The LLM compiles the paired programs and compares
their outcomes to evaluate the candidate condition.
For the paired tests in \cref{lst:candidate-condition}, only the two-branch
if-else update triggers \texttt{0x11}, confirming the single-definition hypothesis.
For the cost check at $L=4004$, $1335$ iterations yield $G=4002$ and full unrolling, 
while $1336$ iterations yield $G=4005$ and switch to partial unrolling.

\emph{Reflection and Revision.} The LLM evaluates the candidate against the
observed outcomes (\cref{lst:condition-reflection}). If the result remains
inconclusive, it revises the candidate and tests another program pair. This
cycle continues until the candidate is validated or rejected. A validated
condition is recorded with its evidence links; a rejected candidate is
discarded.

\begin{lstlisting}[style=preconditiondialogue, breakatwhitespace=true,
    caption={Illustrative reflection query and retained optimization condition after compilation feedback.},
    label={lst:condition-reflection}]
(*@\ding{173}@*) <Reflection query>
Review the candidate condition using the guard for reason
0x11 and the compilation outcomes of the single-update and
if-else-update tests. Decide whether to retain, revise, or
reject the single-definition condition, and explain why.
Return the condition with its supporting evidence, or
propose another paired test if it remains unresolved.

<Reflection output>
Retain the single-definition index variable as an optimi-
zation condition imposed by the recovered check. The guard
for reason 0x11 and the different compilation outcomes of
the two tests support this condition.
\end{lstlisting}

\parh{Optimization Condition Representation.} For loop unrolling, the analysis
identifies eligibility conditions on loop structure, induction updates, and
exits, as well as profitability factors such as code growth and instruction
limits. We represent an optimization condition $\phi$ as a triple:
\begin{equation}
\label{def:precondition}
    \phi = \langle \mathcal{F},\, \mathcal{D},\, \mathcal{V} \rangle
\end{equation}
where $\mathcal{F}$ represents the required operations and control-flow constructs, $\mathcal{D}$ represents their control- and data-flow dependencies, and $\mathcal{V}$ represents the sites where compile-time values or computations may vary. \cref{tab:construction_requirements} shows the resulting representation for loop unrolling.

\begin{table}[tbp]
\centering
\caption{Recovered optimization conditions $\phi = \langle \mathcal{F}, \mathcal{D}, \mathcal{V} \rangle$ for loop unrolling.}
\label{tab:construction_requirements}
\small
\begin{tabularx}{\linewidth}
    {@{}>{\raggedright\arraybackslash}p{0.28\linewidth}>{\raggedright\arraybackslash}X@{}}
\toprule
\textbf{Optimization Pass} & \textbf{Recovered Optimization Conditions $\langle \mathcal{F}, \mathcal{D}, \mathcal{V} \rangle$} \\
\midrule

\texttt{OriLoopUnrolling} ($\phi_{\mathrm{unroll}}$)
&
$\mathcal{F}$: regular counted loop, addition-based induction update, 
single-definition index variable, analyzable exit, and eligible body instructions.
\\
\addlinespace[3pt]
&
$\mathcal{D}$: induction updates reach the loop-exit test and body instructions
remain inside the loop.
\\
\addlinespace[3pt]
&
$\mathcal{V}$: variation sites for trip counts, body complexity, and arithmetic
expressions.
\\

\bottomrule
\end{tabularx}
\end{table}

\begin{figure}[htbp]
\centering
\small
\[
\begin{array}{@{}l@{}}
\textbf{Types and annotations}\\[2pt]
\hspace{3pt}\begin{array}{@{}l@{\hspace{4pt}}l@{}}
\text{Scalar } \sigma & {::=}\;\texttt{void} \mid \texttt{bool} \mid \texttt{char} \mid \texttt{short} \mid \texttt{int} \mid \texttt{long} \\
 & \mid \texttt{unsigned} \mid \texttt{half} \mid \texttt{bfloat16} \mid \texttt{float} \mid \texttt{double} \\[2pt]
\text{Type } \tau & {::=}\;\sigma \mid \mathrm{vec}_n(\sigma) \mid \tau[n] \mid \texttt{struct}\;S \mid \mathrm{ptr}_\mu(\tau) \mid q\;\tau \\[2pt]
\text{MemSpace } \mu & {::=}\;\mathit{generic} \mid \mathit{global} \mid \mathit{shared} \mid \mathit{local} \mid \mathit{register} \\[2pt]
\text{Qualifier } q & {::=}\;\texttt{const} \mid \texttt{volatile} \mid \texttt{restrict} \mid \texttt{\_\_device\_\_} \\
 & \mid \texttt{\_\_managed\_\_} \mid \texttt{\_\_grid\_constant\_\_} \\[2pt]
\text{Uniformity } u & {::=}\;\mathit{uniform} \mid \mathit{varying} \mid \bot
\end{array}\\[8pt]
\textbf{GPU builtins and guarded operators}\\[2pt]
\hspace{3pt}\begin{array}{@{}l@{\hspace{4pt}}l@{}}
\text{Builtin } \mathit{tid} & {::=}\;\texttt{threadIdx}.d \mid \texttt{blockIdx}.d \mid \texttt{blockDim}.d \\
& \mid \texttt{gridDim}.d \mid \texttt{warpSize},\;\; d \in \{\texttt{x},\texttt{y},\texttt{z}\} \\[2pt]
\text{SafeOp } \hat{\otimes} & {::=}\;\mathit{guarded}(\otimes),\;\; \otimes \in \{\texttt{+},\texttt{-},\texttt{*},\texttt{/},\texttt{\%},\texttt{<\!<},\texttt{>\!>}\}
\end{array}\\[8pt]
\textbf{Declarations and launch configuration}\\[2pt]
\hspace{3pt}\begin{array}{@{}l@{\hspace{4pt}}l@{}}
\text{SharedDecl } \mathit{sd} & {::=}\;\texttt{\_\_shared\_\_}\;\tau\,v \mid \texttt{\_\_shared\_\_}\;\tau\,v[n] \\[2pt]
\text{FnAttr } a & {::=}\;\texttt{\_\_launch\_bounds\_\_}(\bar{n}) \mid \texttt{\_\_maxnreg\_\_}(n) \\
 & \mid \texttt{\_\_forceinline\_\_} \mid \texttt{\_\_noinline\_\_} \\[2pt]
\text{FnDecl } \mathit{fd} & {::=}\;(\texttt{\_\_global\_\_} \mid \texttt{\_\_device\_\_})\;[\,a\,]\;\tau\,f(\bar{p}) \\ 
& \{\;\bar{\mathit{sd}};\;\bar{s}\;\} \\[2pt]
\text{GlobalDecl } \mathit{gd} & {::=}\;q\;\tau\,v \mid q\;\tau\,v[n] \mid q\;\tau\,v = c \\[2pt]
\text{Launch } L & {::=}\;\langle\,\mathit{grid},\;\mathit{block},\;\mathit{smem},\;\mathit{arch},\;\mathit{harness}\,\rangle
\end{array}
\end{array}
\]
\caption{Selected syntax of the intermediate representation.}
\label{fig:ir-decl}
\end{figure}

\subsection{Constructing Program Templates}
\label{sec:synthesis}

Next, the LLM translates the optimization conditions from
\cref{sec:binary-recovery} into parameterized program templates in typed IR.
A template consists of a fixed skeleton and two kinds of holes: value holes and
fragment holes.
The skeleton retains the statements and control flow needed to trigger
target optimizations. A value hole is a placeholder for a compile-time value,
such as a trip count or launch dimension. Each fragment hole is associated with
an expected kind: either a single typed expression or a sequence of IR statements.

\parh{Technical Challenge: Choosing the Granularity of Variation.}
Optimization conditions often connect operations that are far apart.
For example, testing register allocation across synchronization requires
defining a value before a barrier and using it afterward. Replacing this
entire region with an unrestricted fragment hole could remove the barrier or the
post-barrier use. Conversely, restricting every fragment hole to a single expression
preserves the skeleton, but cannot introduce new local variables or branches.

To balance structure preservation and diversity, each fragment hole specifies
one of two fragment kinds. A single-expression fragment varies operands and
operators within a fixed statement. A statement-sequence fragment inserts
declarations, assignments, and control flow between fixed statements without
removing or reordering them.

\parh{Typed IR.}
To represent both the fixed skeleton and generated fragments, we design
a typed IR whose syntax is given in \cref{fig:ir-decl}. The IR specifies
scalar and vector types, GPU memory spaces, and kernel launch configurations.
It supports variable declarations, safe arithmetic operators,
GPU built-ins, structured control flow, and template holes.

\parh{Selecting and Composing Optimization Conditions.}
Testing optimizations in isolation can miss bugs caused
by interactions across passes. The LLM therefore selects optimization conditions
$\phi = \langle \mathcal{F}, \mathcal{D}, \mathcal{V} \rangle$
(\cref{def:precondition}) from multiple passes when their required structures,
dependencies, and permitted variation sites can coexist in one template.
For a compatible set $\Phi = \{\phi_1, \dots, \phi_k\}$, template construction
combines their required structures, dependencies, and variation sites:
\begin{equation}
  \mathcal{F}(\Phi) = \bigcup_{i=1}^{k} \mathcal{F}_i, \qquad
  \mathcal{D}(\Phi) = \bigcup_{i=1}^{k} \mathcal{D}_i, \qquad
  \mathcal{V}(\Phi) = \bigcup_{i=1}^{k} \mathcal{V}_i .
\end{equation}
For example, an FMA chain inside a regular counted loop combines
instruction-scheduling and loop-unrolling conditions. Similarly, defining
source values before a barrier and using them afterward combines cross-barrier
value-liveness and synchronization conditions. Incompatible optimization
conditions are not composed.

\parh{Constructing the Fixed Skeleton and Holes.}
Let $\bar{\alpha} = (\alpha_1, \dots, \alpha_m)$ and
$\bar{\square} = (\square_1, \dots, \square_n)$ denote the value holes and
fragment holes, respectively. Each value hole $\alpha_i$ has a domain
$\mathrm{Dom}(\alpha_i)$ of permitted concrete values.

Given $\Phi$, the LLM constructs a template in two steps. First, it translates $\mathcal{F}(\Phi)$ into IR statements and 
orders them according to $\mathcal{D}(\Phi)$ to form the fixed skeleton. For
synchronization, $\mathcal{D}(\Phi)$ places scalar definitions and shared-memory
writes before a barrier, and their uses and reads after it. Second,
the LLM places holes at $\mathcal{V}(\Phi)$, turning compile-time
parameters into value holes $\bar{\alpha}$ and computation sites into typed
fragment holes $\bar{\square}$.
\Cref{def:program-template} formalizes the resulting template.

\begin{definition}[Program Template]
\label{def:program-template}
A program template $\mathcal{T}_{\Phi}(\bar{\alpha};\,\bar{\square})$ for
compatible optimization conditions $\Phi$ is a parameterized partial typed IR program with
a fixed skeleton, value holes $\bar{\alpha}$, and fragment holes
$\bar{\square}$ at $\mathcal{V}(\Phi)$. The skeleton contains the required
operations and control-flow constructs $\mathcal{F}(\Phi)$ and their structural
and data-flow dependencies $\mathcal{D}(\Phi)$.
\end{definition}

\underline{\textit{Example: Constructing a Combined Template.}}
Listing~\ref{lst:template} illustrates a template 
$\mathcal{T}_{\Phi}(\bar{\alpha};\,\bar{\square})$
for a composed set of optimization conditions covering register allocation, vectorization,
redundant-fence elimination, synchronization, loop unrolling, and instruction
scheduling.

The value holes $\bar{\alpha} = (L, K, \texttt{block})$ control the scalar count
and inner-loop bound, outer computation rounds, and launch dimensions, respectively.
For the fragment holes $\bar{\square}$, \texttt{<expr>}, \texttt{<expr4>},
and \texttt{<expr:fma>}
accept single expressions, whereas \texttt{<stmt:pre>},
\texttt{<stmt:loop>}, and \texttt{<stmt:post>} accept statement sequences.

\begin{figure*}[t]
\centering
\begin{minipage}[t]{0.485\textwidth}
\vspace{0pt}
\begin{lstlisting}[style=tpl, columns=fullflexible, keepspaces=true, breaklines=true,
  xleftmargin=12pt, numbersep=4pt,
  caption={Combined template with holes.}, captionpos=b,
  label={lst:template}, aboveskip=0pt, belowskip=0pt, escapeinside={(*@}{@*)}]
template <value:L, value:K, value:block>:
  shared u32  smem [block.x]
  shared f4   smem4[block.x/4]
  lane = threadIdx.x
  tid  = global_thread_id()
  <stmt:pre>
  (*@\hlbox{hla}{v[0:L] = \tfn{defs}(input, tid, <expr>)}\ \ding{172}@*)
  (*@\hlbox{hlb}{fv\ \ \ \ \ = \tfn{defs4}(input, tid, <expr4>)}@*)
  (*@\hlbox{hlb}{smem [lane]\ = \tfn{write}(v[0])}@*)
  (*@\hlbox{hlb}{if ((lane \& 3) == 0)}@*)
  (*@\hlbox{hlb}{\ \ smem4[lane >> 2] = \tfn{write4}(fv)}\ \ding{173}@*)
  (*@\hlbox{hlc}{\tfn{fence\_block}()}@*)
  (*@\hlbox{hlc}{\tfn{fence\_block}()}\ \ding{174}@*)
  (*@\hlbox{hld}{\tfn{barrier}()}@*)
  (*@\hlbox{hld}{x = \tfn{read}(smem [lane\textasciicircum 1])}@*)
  (*@\hlbox{hld}{y = \tfn{read4}(smem4[(lane>>2)\textasciicircum 1])}\ \ding{175}@*)
  barrier() 
  (*@\hlbox{hle}{\tkw{for} k \tkw{in} [0, K):}\ \ding{176}@*)
    (*@\hlbox{hle}{\tkw{pragma} \tkw{unroll}}@*)
    (*@\hlbox{hle}{\tkw{for} i \tkw{in} [0, L):}@*)
      (*@\hlbox{hlf}{x = \tfn{fma}(x, <expr:fma>, v)}\ \ding{177}@*)
    <stmt:loop>
    smem[lane] = write(x)
    barrier()
    x += read(smem[lane^1])
    barrier()
  <stmt:post>
  out[tid] = mix(x, y)
\end{lstlisting}
\end{minipage}\hfill
\begin{minipage}[t]{0.485\textwidth}
\vspace{0pt}
\begin{lstlisting}[style=cuda, columns=fullflexible, keepspaces=true, breaklines=true,
  caption={Illustrative CUDA source generated from the combined template.}, captionpos=b,
  label={lst:sync-span}, aboveskip=0pt, belowskip=0pt]
__shared__ unsigned int smem[256];
__shared__ float4 smem4[64];
unsigned int lane = threadIdx.x;
unsigned int tid = blockIdx.x * blockDim.x + lane;
/*@\hlbox{hla}{\tty{unsigned int} v0 = input[(tid + 1u) \% n] \& 255u;}@*/
/*@\hlbox{hla}{\tty{unsigned int} v1 = input[(tid + 4u) \% n] \& 255u;}@*/
/*@\hlbox{hla}{\tty{unsigned int} v2 = input[(tid + 7u) \% n] \& 255u;}@*/
/*@\hlbox{hla}{\tty{unsigned int} v3 = input[(tid + 10u) \% n] \& 255u;}@*/
/*@\hlbox{hlb}{\tty{float4} fv = \tfn{make\_float4}((\tty{float})v0, (\tty{float})v1,}@*/
/*@\hlbox{hlb}{\ \ \ \ \ \ \ \ \ \ \ \ \ \ \ \ \ \ \ (\tty{float})v2, (\tty{float})v3);}@*/
/*@\hlbox{hlb}{smem[lane] = v0;}@*/
/*@\hlbox{hlb}{\tkw{if} ((lane \& 3u) == 0u) smem4[lane >> 2] = fv;}@*/
/*@\hlbox{hlc}{\tfn{\_\_threadfence\_block}();}@*/
/*@\hlbox{hlc}{\tfn{\_\_threadfence\_block}();}@*/
/*@\hlbox{hld}{\tfn{\_\_syncthreads}();}@*/
/*@\hlbox{hld}{\tty{float} x = (\tty{float})smem[lane \textasciicircum{} 1u];}@*/
/*@\hlbox{hld}{\tty{float4} y = smem4[(lane >> 2) \textasciicircum{} 1u];}@*/
__syncthreads(); // all initial readers finish
/*@\hlbox{hle}{\tkw{for} (\tty{int} k = 0; k < 2; k += 1) \{}@*/
  /*@\hlbox{hle}{\#\tkw{pragma unroll}}@*/
  /*@\hlbox{hle}{\tkw{for} (\tty{int} i = 0; i < 4; i += 1) \{}@*/
    float a = (i == 0) ? (float)v0 : (i == 1) ? (float)v1 : (i == 2) ? (float)v2 : (float)v3;
    /*@\hlbox{hlf}{x = \tfn{fmaf}(x, 0.5f, a);}@*/
  }
  smem[lane] = (unsigned int)x;
  __syncthreads();
  x += (float)smem[lane ^ 1u];
  __syncthreads();
}
if (tid < n)
  output[tid] = __float_as_uint(x) ^ __float_as_uint(y.x) ^ __float_as_uint(y.y) ^ __float_as_uint(y.z) ^ __float_as_uint(y.w);
\end{lstlisting}
\end{minipage}
\vspace{-14pt}
\end{figure*}

The numbered annotations mark the fixed skeleton $\mathcal{F}(\Phi)$ and 
dependencies $\mathcal{D}(\Phi)$ inherited from $\Phi$. 
Annotation \ding{172} defines $L$ input-dependent scalars before a barrier 
and uses them in the inner loop so that they remain live across 
synchronization, while \ding{175} separates shared-memory writes and reads 
with barriers. Annotation \ding{173} uses aligned vector stores to exercise 
vectorization, and \ding{174} places consecutive block-scoped fences to exercise 
redundant-fence elimination. \ding{176} and \ding{177} place an FMA chain 
inside a regular counted loop with an unrolling directive to exercise loop 
unrolling and instruction scheduling.

The statement-sequence fragment holes vary the computations surrounding these
fixed structures. For example, \texttt{<stmt:pre>} can define values used by the
fixed statements, and \texttt{<stmt:post>} can consume values produced by the
loop. Inside the loop, \texttt{<stmt:loop>} adds body computations, while its placement constraints
(\cref{sec:test-generation}) exclude operations such as barriers that require a 
uniform top-level context.

\subsection{Instantiating Templates with the IR-Based Program Generator}
\label{sec:test-generation}

Finally, our generator instantiates templates into complete typed-IR kernels
and lowers them to CUDA test cases. The generator fills value and fragment
holes while preserving the template's fixed skeleton.

\parh{Technical Challenge: Preserving Validity Without Losing Diversity.}
Filling holes with arbitrary code can violate GPU validity or break
the optimization conditions encoded by the template. For example, a generated fragment might
reference out-of-scope variables, place a barrier inside a thread-divergent 
branch, introduce shared-memory data races, or compute dead values that the 
compiler trivially eliminates. Conversely, overly restrictive generation 
limits control- and data-flow diversity. The generator must therefore track 
program context so that each generated fragment is valid at its insertion point 
and contributes to an observable output.

\parh{Context-Sensitive Template Instantiation.}
For a program template $\mathcal{T}_{\Phi}(\bar{\alpha};\,\bar{\square})$
(\cref{def:program-template}), let $\bar{c} = (c_1, \dots, c_m)$ and 
$\bar{s} = (s_1, \dots, s_n)$ be the concrete 
values and IR fragments assigned to its value and fragment holes,
respectively. Each value $c_i$ is chosen from $\mathrm{Dom}(\alpha_i)$. 
Each fragment hole $\square_j$ is associated with an expected kind
$\kappa_j \in \{\mathrm{Expr}(\tau), \mathrm{StmtSeq}\}$. 
We write $\Gamma_j, \Pi_j \vdash s_j : \kappa_j$ to mean that fragment $s_j$
has kind $\kappa_j$, is well typed under the in-scope variable environment
$\Gamma_j$, and satisfies the program-point constraints $\Pi_j$ (such as
control-flow uniformity and launch bounds). Variables read from outside $s_j$
must belong to $\Gamma_j$, while declarations inside a statement sequence
extend the scope for subsequent statements. These checks cover fragment kind,
type, scope, backend support, uniformity, and launch geometry. The full
GPU-specific safeguards applied during generation and lowering are described in
\cref{sec:implementation}.

\begin{algorithm}[tbp]
  \captionsetup{font=small}
  \caption{Context-sensitive template instantiation.}
  \label{alg:template-instantiation}
  \footnotesize
  \algrenewcommand{\algorithmicindent}{1em}
  \begin{algorithmic}[1]
    \Function{Instantiate}{$\mathcal{T}_{\Phi}$: template, $\bar{c}$: values for $\bar{\alpha}$}
      \State $\mathcal{K} \gets \Call{FillValueHoles}{\mathcal{T}_{\Phi}, \bar{c}}$
      \State $C \gets \Call{InitContext}{\bar{c}}$
      \For{$n \in \Call{ProgramOrder}{\mathcal{K}}$}
        \If{$n$ is a fixed IR node}
          \State $C \gets \Call{UpdateContext}{n,C}$
        \ElsIf{$n$ is a fragment hole}
          \State $r \gets \Call{FragmentGen}{n,C}$; $\Call{Replace}{n,r}$
          \State $C \gets \Call{UpdateContext}{r,C}$
        \EndIf
      \EndFor
      \State \Return $\mathcal{K}$
    \EndFunction
    \Function{FragmentGen}{$\square$: fragment hole, $C$: context}
      \If{$\square$ accepts a single expression}
        \State \Return \Call{TypedExpr}{\ensuremath{\square},C}
      \EndIf
      \State $S \gets \langle\rangle$; $b \gets \Call{Budget}{\ensuremath{\square}}$
      \While{$b>0$}
        \State $R \gets \{g \mid \Call{CanRun}{g,C,\ensuremath{\square}}\}$
        \If{$R=\emptyset$} \State \textbf{break} \EndIf
        \State $g \gets \Call{WeightedSelect}{R}$
        \State $s \gets \Call{Generate}{g,C}$; $S \gets S \mathbin{\|} s$
        \State $C \gets \Call{UpdateContext}{s,C}$
        \State $b \gets b-\Call{Cost}{g}$
      \EndWhile
      \State \Return $S$
    \EndFunction
  \end{algorithmic}
\end{algorithm}

\Cref{alg:template-instantiation} summarizes the generic instantiation loop,
which fills all holes in a single program-order pass.
After binding $\bar{\alpha}$ to $\bar{c}$ and initializing the context
$C = (\Gamma, \Pi)$, it traverses the kernel $\mathcal{K}$ and updates
$C$ after every fixed node or generated fragment, allowing later holes to reuse
earlier definitions. At each fragment hole $\square$, \textsc{FragmentGen}
either synthesizes a single typed expression (\textsc{TypedExpr}) or repeatedly
invokes fragment generators to emit declarations, assignments, or bounded
control flow up to a size budget. Before each invocation, \textsc{CanRun} filters out
generators whose operand types or placement constraints (e.g., uniform control
flow for barriers) do not hold in $C$.

\underline{\textit{Example: Instantiating the Combined Template.}}
We instantiate the template in \cref{lst:template}
with $L=4$, $K=2$, and \texttt{block}=(256,1,1). \Cref{lst:sync-span} shows the
emitted CUDA kernel.

The generator first fills \texttt{<expr>} with bounded unsigned loads masked to
eight bits, producing four input-dependent scalars \texttt{v0} to \texttt{v3}.
It then fills \texttt{<expr4>} with a vector construction that converts these
scalars to \texttt{float} and combines them into a \texttt{float4} value \texttt{fv}.
Inside the inner loop,
the generator fills \texttt{<expr:fma>} with \texttt{0.5f}. Across iterations,
\texttt{v} selects \texttt{v0} to \texttt{v3} and is bound to \texttt{a} in
\cref{lst:sync-span}, producing \texttt{fmaf(x, 0.5f, a)}. This keeps the counted
loop regular and connects all four pre-barrier scalars to post-barrier
computations. The matching colors in \cref{lst:template,lst:sync-span} show that
all fixed structures remain intact.

\parh{IR Lowering.}
After instantiation, the emitter generates CUDA C++ source from the
completed IR kernel. The emitter preserves the order of the template's fixed
statements to retain control- and data-flow dependencies and optimization
conditions encoded by the template. The safeguards applied during generation
and lowering are described in \cref{sec:implementation}.

\section{Implementation}
\vspace{-8pt}
\label{sec:implementation}
\parh{Prototype and Template Interface.}
We implement the prototype in approximately 8K lines of Python code with
coding-agent assistance.
For offline optimization-condition recovery, we use PyGhidra~\cite{pyghidra} to
extract pass tables, diagnostic-string cross-references, and decompiled functions
from \cicc and \ptxas.
Based on the recovered optimization conditions, an LLM generates classes
implementing \texttt{KernelTemplate}.
After loading these classes by name from a registry,
the generator binds their parameters and fills fragment holes with typed-IR
fragments while preserving the fixed skeleton's control- and data dependencies.
It then places the instantiated body inside a bounded loop and folds
selected generated values into a per-thread accumulator. Each thread writes its
final accumulated value to its own output slot. The CUDA
emitter produces a self-contained CUDA test case using the safety guards described
later in this section. A host harness 
initializes inputs, launches the kernel, and computes an output checksum.
The manifest records the template name, parameter values, and seed for
reproduction. The differential-testing pipeline~\cite{10.1145/1295014.1295038}
builds each test under multiple
compiler configurations and compares their checksums to flag potential
bugs (\cref{sec:evaluation-setup}).

\parh{GPU Safety Guards During Generation and Lowering.}
The generator enforces arithmetic safety during IR construction and source lowering. 
The expression builder represents potentially unsafe signed arithmetic and division, 
remainder, and shift operations as \texttt{SafeBin} nodes, recording their promoted result types. 
The emitter lowers these nodes into guarded macros.
Shift operations check invalid operands, while signed addition and multiplication use 
unsigned arithmetic to avoid signed-overflow undefined behavior. Ordinary integer 
multiplication is also guarded during lowering as a fallback.

Memory accesses and synchronization are constrained separately. The generator bounds 
input and shared-memory indices to their allocated extents. It also assigns a single
writer to each shared-memory slot. Static predicates reject barriers inside
thread-divergent branches or loops; unknown uniformity is conservatively treated as
divergent. Accordingly, generated kernels separate shared-memory writes and reads with
block-wide barriers outside divergent branches, and assign each thread a distinct output
element. These safeguards keep generated kernels within CUDA
execution constraints~\cite{cuda_programming_guide,nvidia-best-practices}.
\section{Evaluation}
\label{sec:evaluation}

We evaluate our framework on production CUDA compilers to answer three questions:

\begin{itemize}[leftmargin=*,topsep=0pt,partopsep=0pt]
    \item Q1: Can our framework find deep misoptimization bugs in CUDA compilers? 
    (\cref{sec:bug-finding} and \cref{sec:case-studies})
    \vspace{-8pt}
    \item Q2: How does our framework compare to existing CUDA compiler fuzzers? 
    (\cref{sec:baseline-comparison})
    \vspace{-8pt}
    \item Q3: How do individual components contribute to our framework? 
    (\cref{sec:ablation-study})
\end{itemize}
\vspace{-8pt}
\subsection{Experimental Setup}
\label{sec:evaluation-setup}

\parh{Experimental Environment.}
All experiments run on an Ubuntu 26.04 LTS workstation with
a 64-core Ryzen 7980X processor and 128 GB of RAM.
We evaluate our framework on three NVIDIA GPUs: a GeForce RTX 2080 based on Turing
(\texttt{sm\_75}), a GeForce RTX 3090 based on Ampere (\texttt{sm\_86}), and a
GeForce RTX 4080 based on Ada (\texttt{sm\_89}). All experiments use CUDA 13.3
\nvcc.

\parh{Offline Preparation.}
We use DeepSeek 4.1 Flash as the default LLM for this stage.
From CUDA \texttt{cicc} and \texttt{ptxas}, our binary analysis extracts
290 pass names, 605 diagnostic strings, and 1,203 configuration knobs. 
Our framework's offline analysis proposes 3,180 candidate conditions 
across the 290 passes. Differential compilation filters out unverified 
candidates and converges in 1.8 iterations on average, 
yielding 2,310 verified conditions that compose into 112 valid templates.
We use these templates for all subsequent experiments.

\parh{Bug Detection.}
For each test case, we compile all optimization levels (\texttt{-O0} through
\texttt{-O3}) with CUDA 13.3, applying each level through both \texttt{-Xcicc}
and \texttt{-Xptxas}. We run the
resulting CUBINs with identical inputs and launch dimensions,
then compare checksums computed from thread-owned outputs.
If the checksums disagree, we retain the case for minimization.

\parh{Bug Triage.}
To identify distinct bugs, we first automatically minimize error-triggering
test cases with Perses~\cite{10.1145/3180155.3180236}.
For initial grouping, we use a two-step procedure: first, we normalize each
minimized program and compute its hash; second, we group programs with the same
hash and pass-disabling flag.
By default, the generator applies the GPU safety guards described in
\cref{sec:implementation} so that the generated test cases are guaranteed to be free of undefined behavior. This ensures that the bugs we report are genuine compiler bugs. This is also reflected in the fact that all the bugs we found have been confirmed or fixed by NVIDIA.

\subsection{Overall Bug-Finding Results}
\label{sec:bug-finding}

\parh{Overall Findings.}
During a two-month testing campaign, our framework has found 69 
bugs in NVIDIA's CUDA compiler after manual deduplication: 18 in \texttt{cicc} and 
51 in \texttt{ptxas}.
Of these, 67 are due to incorrect optimizations and two are compiler crashes.
Version bisection shows that these bugs have persisted in CUDA for an average 
of three years, with the oldest persisting for over 11 years.

\parh{Affected Compiler Components.}
To investigate all 69 bugs, we perform pass-level attribution 
via targeted pass-disabling interventions and PTX/SASS differential 
analysis, mapping them to 38 distinct passes across the CUDA compilers.
Of these bugs, 51 (73.9\%) span 27 \ptxas backend passes, while 18 (26.1\%)
span 11 \cicc middle-end and lowering passes.

\parh{Multi-Pass Interactions.}
Among these bugs, 39 (56.5\%) stem from interactions among multiple passes
while the remaining 30 (43.5\%) involve a single pass. These results support
our framework's use of composed optimization conditions. Our framework also finds GPU-specific
bugs in both \cicc's LLVM-based middle end and its \texttt{-O0} lowering paths.

\subsection{Case Studies}
\label{sec:case-studies}

We examine three bugs to show how preserving optimization conditions exposes
compiler faults.

\parh{Barrier-Crossing Load Motion.}
\Cref{lst:cicc-barrier} shows a \texttt{cicc} miscompilation at \texttt{-O3}
that illegally sinks shared-memory loads across \texttt{\_\_syncthreads()},
turning a race-free kernel into a data-racy binary. Triggering this bug
requires composing loop unrolling, nested-loop register pressure (live
accumulators \texttt{a0}--\texttt{a6}), barrier synchronization, and a
cross-iteration def-use chain on \texttt{a6}; removing any component prevents
the fault. Across iterations \texttt{i0 = 0} and \texttt{i0 = 1}, valid
execution follows a strict order (\ding{172}--\ding{179}): at the end of
\texttt{i0 = 0}, each thread writes to \texttt{sh[tid]} (\ding{172}),
synchronizes at \texttt{bar1} (\ding{173}), reads neighbor slots
\texttt{sh[(tid+89)\&127]} and \texttt{sh[tid\^{}107]} (\ding{174}) to update
\texttt{a6} (\ding{175}), and waits at \texttt{bar2} (\ding{176}). Only after
all threads pass \texttt{bar2} does \texttt{i0 = 1} overwrite \texttt{sh[tid]}
(\ding{177}), synchronize at \texttt{bar3} (\ding{178}), and enter the inner
loop (\ding{179}) where the updated \texttt{a6} is consumed.

\begin{lstlisting}[
    style=artifactc,
    basicstyle=\ttfamily\fontsize{7}{8}\selectfont,
    caption={Race-free kernel triggering \texttt{cicc} load-motion bug.},
    label={lst:cicc-barrier},
    escapeinside={(*@}{@*)}
]
// ... (Define live accumulators a0-a6)
__shared__ unsigned sh[128];
#pragma unroll
for (int i0 = 0; i0 < 40; ++i0) {
  sh[tid] = expr_w1(in, i0, a1);      // (*@\ding{177}@*), i0 = 1
  __syncthreads();                    // (*@\ding{178}@*), bar3
  for (short i1 = 0; i1 < 10; i1 += 2) { 
    sh[tid] = expr_win(in, out, i1);  // (*@\ding{179}@*), i0=1, i1=0
    ... // use a6
  }
  sh[tid] = in[base + idx_w4(i0)];    // (*@\ding{172}@*), i0 = 0
  __syncthreads();                    // (*@\ding{173}@*), bar1
  unsigned t5 = sh[(tid + 89) & 127] 
            + sh[tid ^ 107];          // (*@\ding{174}@*), cross-thread read
  a6 ^= t5;                           // (*@\ding{175}@*), Calculate a6
  __syncthreads();                    // (*@\ding{176}@*), bar2
}
\end{lstlisting}

\Cref{lst:barrier-ptx} shows how \texttt{cicc -O3} breaks this 
synchronization order in PTX. Because the full unrolling and multiple live 
accumulators create high register pressure, the optimizer attempts to shorten 
live ranges by sinking the computation of \texttt{a6} (\ding{175}) and its 
feeding shared-memory loads (\ding{174}) toward their next use inside 
\texttt{i0 = 1}'s inner loop (after \ding{179}). Due to incomplete read-fence 
modeling on \texttt{bar.sync}, \texttt{cicc} leaves only address calculations 
between \texttt{bar1} (\ding{173}) and \texttt{bar2} (\ding{176}), and moves 
both \texttt{ld.shared} instructions (\ding{174}, lines~6--7) past 
\texttt{bar2} directly before \texttt{i0 = 1}'s \texttt{st.shared} (\ding{177}, 
line~8) with no intervening barrier. Consequently, a thread reading a 
neighbor slot in \ding{174} races with that neighbor overwriting the same 
slot in \ding{177}, silently corrupting outputs on GPU hardware.

\begin{lstlisting}[
    style=artifactcode,
    float=tb,
    belowskip=-20pt,
    basicstyle=\ttfamily\fontsize{7}{8}\selectfont,
    caption={Incorrect cross-barrier load sinking in PTX.},
    label={lst:barrier-ptx},
    escapeinside={(*@}{@*)}
]
st.shared.u32 [%r20], %r2929;  // (*@\ding{172}@*), i0 = 0
bar.sync      0;               // (*@\ding{173}@*), bar1
... Address Calculation        // Without Shared-mem Operation
bar.sync      0;               // (*@\ding{176}@*), bar2
...                            // i0 = 1
ld.shared.u32 %r2915, [%r137]; // (*@\ding{174}@*), [BUG] cross-thread read
ld.shared.u32 %r2914, [%r134]; // (*@\ding{174}@*), [BUG] cross-thread read
st.shared.u32 [%r20], %r141;   // (*@\ding{177}@*), [RACE] NO sync. i0 = 1
bar.sync      0;               // (*@\ding{178}@*), bar3
st.shared.u32 [%r20], %r30;    // (*@\ding{179}@*), i0=1, i1=0
...                            // (*@\ding{175}@*), Calculate a6
\end{lstlisting}

\parh{Incorrect Predicate Simplification During Loop Unrolling.}
\Cref{lst:unroll-trigger} shows a minimized kernel with nested counted loops
($2 \times 48$ iterations) that repeatedly accumulate an idempotent Boolean OR
(\texttt{v\_24 |= ...}) alongside input-dependent loads and shifts. While \texttt{-O0} and
\texttt{-O1} produce the expected output (\texttt{234183369}), \texttt{-O2} and
\texttt{-O3} miscompile the kernel, outputting
\texttt{234183368}.

\label{sec:unroll_case}
\begin{lstlisting}[
    style=artifactc,
    basicstyle=\ttfamily\fontsize{7}{8}\selectfont,
    caption={Loop structure triggering the \ptxas bug.},
    label={lst:unroll-trigger}
]
bool v_24 = false;
for (int rep = 0; rep < 2; ++rep) {
    for (int k = 0; k < 48; ++k) {
        v_24 |= (bool)(short)v_29;
        ...
    }
    ...
    result ^= (unsigned int)v_24;
}
\end{lstlisting}

At \texttt{-O2} and \texttt{-O3}, \texttt{ptxas} unrolls both loops and
duplicates the predicate accumulation. It then incorrectly simplifies one
unrolled step into a constant-true operation (\cref{lst:unroll-sass}).
Valid iterations emit \texttt{PLOP3.LUT} with truth-table immediate
\texttt{0xa8}, whereas the faulty step emits \texttt{0xff}. 
This assigns \texttt{v\_24} to \texttt{true} even though it should be \texttt{false}, flipping the output's least significant
bit. Triggering this bug requires nested counted loops that satisfy
unrolling eligibility and profitability conditions, while keeping the
accumulator live across iterations. Our framework's templates preserve both properties.

\begin{lstlisting}[
    style=artifactcode,
    basicstyle=\ttfamily\fontsize{7}{8}\selectfont,
    caption={Predicate operations in SASS.},
    label={lst:unroll-sass}
]
# Correct: predicate OR
PLOP3.LUT P1, PT, P1, P0, PT, 0xa8, 0x0;

# Incorrect: constant true
PLOP3.LUT P1, PT, P0, !PT, P1, 0xff, 0x0;
\end{lstlisting}

\parh{Incorrect Narrowing During Branch Predication.}
\label{sec:predication_case}
\Cref{lst:predication-trigger} shows a minimized conditional selection between 
two 16-bit integer conversions. For thread
\texttt{t = 2} with \texttt{s = 1013916571}, the guard \texttt{f < t / 32u} is
\texttt{false}, so the kernel must return the lower 16 bits of \texttt{s}
(\texttt{9115}). \texttt{cicc} emits identical PTX across optimization levels. 
But \texttt{ptxas -O3} outputs the un-narrowed 32-bit value \texttt{1013916571}.

\begin{lstlisting}[
    style=artifactc,
    basicstyle=\ttfamily\fontsize{7}{8}\selectfont,
    caption={Conditional selection triggering the \ptxas bug.},
    label={lst:predication-trigger}
]
unsigned short c = (f < t / 32u) ? 
    (unsigned short)(signed char)s : (unsigned short)s;
\end{lstlisting}

At \texttt{-O0}, \texttt{ptxas} emits \texttt{SEL} followed by an unconditional
\texttt{PRMT} that narrows the result to 16 bits. At \texttt{-O3}, the
\texttt{OriDoPredication} pass lowers the selection using false-arm predicate
\texttt{P0} (\cref{lst:predication-sass}), guarding both byte-permute
(\texttt{PRMT}) instructions with \texttt{@!P0} (true arm only). When the false
arm is taken, both \texttt{PRMT}s are skipped, and an unpredicated
\texttt{IMAD.MOV.U32} forwards the raw 32-bit register \texttt{R20} to the
store. Moving the selection outside its enclosing branch or adding one
arithmetic operation per arm causes \texttt{ptxas} to emit an unconditional
\texttt{LOP3.LUT} mask (\texttt{0xffff}) that hides the bug. The template must
therefore preserve both the nested control flow and the type conversion of
each selection arm to expose this failure.

\begin{lstlisting}[
    style=artifactcode,
    basicstyle=\ttfamily\fontsize{7}{8}\selectfont,
    caption={Incorrect predicated conversion in SASS.},
    label={lst:predication-sass}
]
@!P0 PRMT R16, R20, 0x8880, RZ
@!P0 PRMT R20, R16, 0x7710, RZ
IMAD.MOV.U32 R17, RZ, RZ, R20
@!P1 STG.E [...], R17
\end{lstlisting}

We further investigate the impact of this miscompilation using an outlier-aware 
mixed-precision KV-cache workload. The workload stores normal channels 
as INT8 and outlier channels as UINT16, with metadata packed into the 
upper 16 bits. During dequantization, the upper bits must be masked before 
converting the codes into floating-point keys. However, \ptxas incorrectly 
eliminates the required masking operation under the predicated conversion 
pattern. Compared to eager execution, the compiled kernel corrupts
dequantized keys and causes relative errors of $1.4596$ in attention outputs and
$1.8966$ in final logits, silently altering LLM inference results.

\begin{lstlisting}[
    style=artifactpython,
    basicstyle=\ttfamily\fontsize{7}{8}\selectfont,
    caption={Mixed-precision KV-cache dequantization.},
    label={lst:kv-dequant}
]
c16 = torch.where(~outlier_mask, 
    raw.to(torch.int8).to(torch.int16),
    raw.to(torch.int16),)
qb = (c16.to(torch.int32) & 0xFFFF) + bias
k_normal = qb.to(torch.int16).float() * 0.25
k_outlier = qb.float() / 1024.0
k = torch.where(outlier_mask, k_outlier, k_normal)
\end{lstlisting}

\subsection{Comparison with Existing Fuzzers}
\label{sec:baseline-comparison}

\parh{Baselines and Comparison Setup.}
We compare our framework with CUDAsmith~\cite{cudasmith2020}.
CUDAsmith is the only CUDA compiler fuzzer available. It generates random
kernels with GPU-specific features.
We evaluate the tools from two complementary perspectives: how many distinct
bugs they find for a fixed number of tests, and how many they find within a
fixed amount of time. For the first experiment, CUDAsmith and our framework each
generate 20,000 test cases per run. To mitigate the impact of randomness, we
repeat each experiment five times and report the median number of distinct
bugs. For the second experiment, each method is allowed to run for 24 hours.
The 24-hour budget includes test generation, four-level \nvcc compilation
(\texttt{-O0} through \texttt{-O3}), and execution.

\begin{figure}[H]
    \centering
    \includegraphics[width=\linewidth]{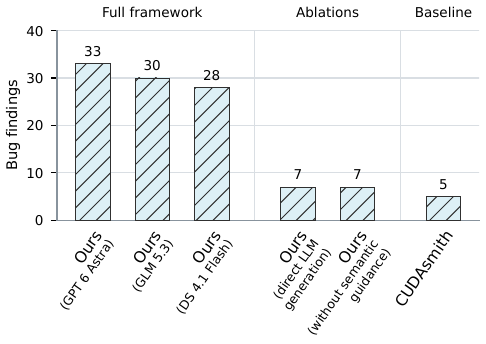}
    \caption{Median bug findings over five runs of 20,000 test cases per method in the baseline comparison.}
    \label{fig:combined-differentials}
\end{figure}%

\parh{Bug Finding under Fixed Test Budget.}
Over 20,000 test cases (\cref{fig:combined-differentials}), our framework uncovers 28 
distinct bugs under the default configuration, finding 5.6$\times$ as many bugs as 
CUDAsmith (5 bugs). Even at an identical test-case budget, unguided primitive 
injection in CUDAsmith rarely establishes or preserves the data dependencies 
and code structures required to trigger deep compiler optimizations.

\begin{figure}[htbp]
    \centering
    \includegraphics[width=\linewidth]{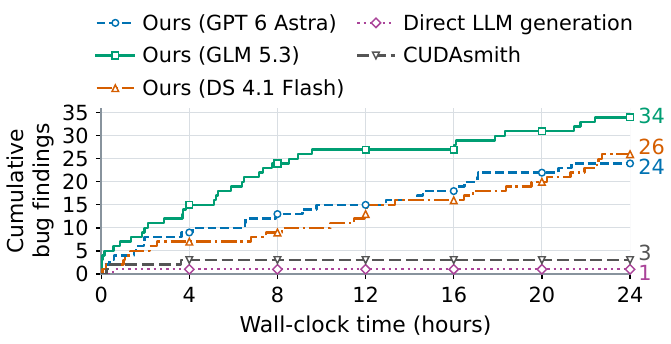}
    \caption{Cumulative bug findings over 24 hours.}
    \label{fig:wall-clock-bug-finding}
\end{figure}%

\parh{Bug Finding over 24-Hour Wall-Clock Time.} 
CUDAsmith uncovers 3 bugs within the first few hours before
plateauing, as unguided random generation repeatedly exercises shallow frontend 
and instruction-encoding paths. In contrast, our framework continuously exposes new 
miscompilations throughout the 24-hour window, reaching 26 distinct bugs 
(8.6$\times$ CUDAsmith). \cref{fig:wall-clock-bug-finding} tracks online fuzzing time. 
Our framework's offline preparation is a one-time overhead (2 hours) amortized across 
GPU architectures and compiler releases.

\parh{Generation Throughput and Offline Cost.} 
On a single CPU core, our framework's local 
typed-IR generator produces 1,280 test cases/min, achieving 3.8$\times$ the throughput of 
CUDAsmith (334 test cases/min). Using DeepSeek API pricing as a cost basis~\cite{deepseek-api-pricing}, 
our framework incurs approximately 2 USD in total one-time offline API charges for binary 
analysis, condition derivation, and constructing all 112 templates. Because the 
templates are instantiated locally, our framework incurs zero online
API cost during fuzzing.

\subsection{Ablation Study}
\label{sec:ablation-study}

In this section, we evaluate how LLM selection, parameterized program templates,
and semantic guidance affect our framework's bug-finding effectiveness. We use the same
20,000-test and 24-hour settings as in \cref{sec:baseline-comparison}.

\parh{LLM Configurations.}
To evaluate the sensitivity of our findings to the underlying LLM, we compare
DeepSeek 4.1 Flash, GLM 5.3,
and GPT 6 Astra. Over 20,000 test cases, these configurations uncover 28, 30,
and 33 distinct bugs, respectively, compared with 5 for CUDAsmith
(\cref{fig:combined-differentials}). Thus, the GPT configuration finds
6.6$\times$ as many bugs as CUDAsmith under the same test-case budget.
In the median 24-hour runs, CUDAsmith, DeepSeek 4.1 Flash, GLM 5.3, and GPT 6 Astra
execute 11,683, 21,224, 24,578, and 13,253 test cases and uncover 3, 26, 34,
and 24 distinct bugs, respectively (\cref{fig:wall-clock-bug-finding}).
Although GPT 6 Astra executes fewer test cases than the DeepSeek and GLM
configurations, it still uncovers 24 distinct bugs. Our manual analysis shows
that GPT tends to generate templates with denser
control flow and loop nests, which increase per-kernel GPU execution time.

\parh{Program Templates.}
To measure the impact of parameterized templates and local IR instantiation, we
replace them with direct LLM generation while keeping the composed optimization
conditions and harness safety rules unchanged. DeepSeek 4.1 Flash then synthesizes
complete CUDA test cases online. Over 20,000 test cases, this variant uncovers
7 distinct bugs, compared with 28 for our full framework. Furthermore, online synthesis
generates only 7.7 test cases/min via an API running at 172 tokens/s,
166$\times$ slower than our framework's 1,280 cases/min local generator, and costs
roughly 50 USD per 20,000 tests, compared with our framework's fixed 2 USD offline cost.
Bottlenecked by online latency, direct LLM generation finds only one bug over 24 hours
(\cref{fig:wall-clock-bug-finding}), compared with 26 for our framework.

\parh{Optimization Condition Recovery Guidance.}
We also ablate our optimization condition recovery pipeline, which is guided by our four steps of binary analysis (\cref{sec:optimization-recovery}).  In this configuration, the LLM constructs program templates directly from the decompiled compiler code without our pipeline's guidance for extracting optimization conditions. Over 20,000 generated test cases, this configuration yields 7 distinct bugs, compared with 28 for our full framework.

\section{Related Work}
\label{sec:related}

\parh{GPU Compiler Testing.}
CUDAsmith~\cite{cudasmith2020} adapts random compiler testing to CUDA by
generating kernels that test GPU programming-model features. The
comparison in \Cref{sec:baseline-comparison} uses it as an external baseline.
GPU-aware structures alone do not necessarily generate the source structures
needed to test specific optimizations.
CLsmith extends random differential testing to
OpenCL kernels~\cite{clsmith}. A broad body of work also tests GPU shader
compilers and shader translation pipelines~\cite{10.1145/3729305,
10.1145/3133917,10.1109/ICSE48619.2023.00201,10.1145/3658644.3690209,
10.1145/3591294,10.1145/3453483.3454092,10132287,10.1145/3571253}.
Our method identifies optimization conditions through binary analysis and 
constructs parameterized templates to preserve the target conditions.

\parh{Optimization-Directed Testing.}
Prior work targets compiler optimizations through pass-aware 
fuzzing~\cite{Tzer,IRFuzzer,
gapforge,299760,10.1145/3453483.3454030,10.1145/3678722.3685533,
10.1145/3591295,10.1145/2771783.2771785,
10.1145/3503222.3507744},
compilation-space exploration~\cite{10.1109/ICSE48619.2023.00016,10.1145/3600006.3613140},
and missed-optimization detection~\cite{10.1145/3503222.3507764}.
For instance, TargetFuzz~\cite{targetfuzz2025} and 
Optimuzz~\cite{optimuzz} rely on unit-test corpora or pass-level coverage 
instrumentation, while Artemis~\cite{10.1145/3600006.3613140} mutates 
semantics-preserving structures for open-source JITs.
Unlike these approaches, our framework uses semantic information in closed-source binaries
and compilation feedback to recover optimization conditions.

\parh{Grammar- and Template-Based Generation.}
General compiler fuzzers maintain program validity using generation 
policies~\cite{csmith, YARPGen, 10.1145/3676641.3716270}, coverage-guided 
mutations~\cite{grayC}, or equivalence modulo 
inputs~\cite{10.1145/2594291.2594334, 10.1145/2983990.2984038}.
Template-based fuzzers instantiate partial programs containing holes. 
JAttack~\cite{10.1145/3551349.3556958} relies on manually written 
Java templates, whereas LeJit~\cite{10.1145/3643777} and TemuJS~\cite{10.1145/3763154} 
extract templates from existing code corpora.
Consequently, both remain bounded by human effort or observed code patterns. 
In contrast, our framework automatically constructs
templates offline by representing binary-derived, multi-pass conditions in fixed
skeletons and instantiating holes under CUDA program safety constraints.

\parh{LLM-Assisted Compiler Testing.}
Recent fuzzers leverage LLMs to synthesize test cases online from documentation 
or source code, such as WhiteFox~\cite{whitefox}, 
Fuzz4All~\cite{10.1145/3597503.3639121} and LegoFuzz~\cite{10.1145/3763079}.
These systems keep model inference in the test-generation loop, so generation
cost grows as testing continues.
To reduce LLM cost, MetaMut~\cite{10.1145/3622781.3674171} generates AST mutators 
offline to edit existing C/C++ programs.
MetaMut applies AST-level edits to an input program, whereas the GPU optimization
conditions targeted by our framework can span multiple statements and threads. To retain
these dependencies, our framework constructs typed-IR templates offline with fixed
skeletons that retain the required statements and data flow.

\section{Conclusion}
\label{sec:conclusion}

We present an optimization-targeted testing framework for closed-source 
CUDA compilers. Combining semantic-guided binary analysis with paired-compilation 
feedback, our framework recovers optimization conditions, encodes them into parameterized 
templates, and instantiates them locally via a typed-IR generator into 
CUDA C++ kernels. Across our campaigns on NVIDIA's CUDA compiler, our framework 
uncovered 69 confirmed or fixed bugs, out of which 67 are misoptimizations; it substantially 
outperforms CUDAsmith under the same budget.

\bibliographystyle{plainurl}
\bibliography{bibliography/references}
\end{document}